\documentclass[a4paper,11pt]{article}
\usepackage[T1]{fontenc}
\usepackage[utf8]{inputenc}
\usepackage{lmodern}
\usepackage[margin=22mm,top=22mm,bottom=22mm]{geometry}
\usepackage{amsmath,amssymb,etoolbox}
\usepackage{xcolor,booktabs,array,longtable}
\newif\ifnotes \notesfalse

\usepackage[
  colorlinks=true,
  linkcolor=black,
  citecolor=black,
  urlcolor=black,
  pdftitle={A journey through the Bell--CHSH inequality in Quantum Field Theory},
  pdfauthor={M. S. Guimaraes, I. Roditi, and S. P. Sorella}
]{hyperref}
\AtBeginEnvironment{itemize}{\setlength{\itemsep}{0pt}\setlength{\parsep}{0pt}}
\begin{document}
\vspace*{2mm}
\begin{center}
{\LARGE\bfseries A journey through the Bell--CHSH inequality in Quantum Field Theory\par}
\vspace{6mm}
{\large M. S. Guimaraes$^1$, I. Roditi$^2$, and S. P. Sorella$^1$\par}
\vspace{3mm}
{\small $^1$UERJ -- Universidade do Estado do Rio de Janeiro, Instituto de F\'isica,\\
Departamento de F\'isica Te\'orica, Rio de Janeiro, Brazil\\[2mm]
$^2$CBPF -- Centro Brasileiro de Pesquisas F\'isicas, Rio de Janeiro, Brazil\par}
\end{center}
\vspace{2mm}
\begin{center}\large\bfseries Abstract\end{center}
\noindent
We review our research trajectory on the Bell--Clauser--Horne--Shimony--Holt (Bell--CHSH) inequality in relativistic quantum field theory, from 2022 to the present. Our central objective has been to move from general existence theorems for strong Bell correlations to the construction of explicit local observables whose correlations can be evaluated directly. By revisiting a sequence of papers, we trace the different obstacles posed by fermionic and bosonic fields, the role of modular theory and modular localization in organizing the test functions, and the steps that led to two strictly local free-field vacuum constructions approaching Tsirelson's bound: even Majorana bilinears in the fermionic case and finite Weyl polynomials mixing anticommuting local axes in the scalar case. Because several earlier publications in this trajectory share a small set of underlying structural errors, we also use this review to correct our published record in one place. We establish the field-theoretic covariance proof that bounded functions of a single smeared scalar field admit a local hidden-variable model in any regular quasifree state, an operator identity bounding uncentered combinations of four positive contractions by 2 in every state, and the coincidence of the classical and quantum bounds for phase-valued unitary settings in both Bell--CHSH and Mermin tests. Alongside these obstructions, we identify and correct specific locality, operator-algebra, normalization, cat-state, and detector-channel errors across our 2022--2026 papers, and clarify which constructions and methods stand. Finally, we outline two open directions: connections with Majorana edge modes in condensed-matter platforms and extensions to interacting quantum field theories.
\par
\vspace{10mm}

\section{Introduction}\label{sec:intro}

The aim of this article is to give a panoramic view of our research trajectory on the Bell--Clauser--Horne--Shimony--Holt (Bell--CHSH) inequality in relativistic quantum field theory \cite{ref1,ref2}. We bring together works that address different sides of a single question: how can abstract existence theorems for strong Bell correlations in the vacuum be turned into explicit local observables whose correlations can be computed directly? By placing these papers in one narrative, we trace the conceptual connections between them and explain how successive obstacles forced changes in the choice of observables and in the methods used to build them. An earlier review \cite{ref48} covered our program up to 2024, and several conclusions published both before and after it do not hold. Because many of those errors share a small set of underlying obstructions, we collect and correct our published record systematically in Section~\ref{sec:corrections}, stating explicitly which reported values are withdrawn and which constructions survive.

In relativistic quantum field theory, Alice's and Bob's measurements are associated with spacelike separated regions. Even in free theories, finding appropriate local observables and evaluating their correlations is a nontrivial task. The fermionic and bosonic cases expose different facets of this problem: the canonical anticommutation relations make bounded dichotomic fields immediately available in the former, while a different construction is needed in the latter. Numerical investigations revealed the limitations of our initial attempts, and modular theory together with modular localization supplied the organizing principles for the constructions that succeeded. Our emphasis throughout is on explicit free-field constructions and on the precise sense in which they approach Tsirelson's bound, $2\sqrt{2}$. An additional lesson of the journey is that boundedness and dichotomicity alone do not suffice. In a quasifree bosonic state, local commutativity across spacelike separation must be paired with settings that mix noncommuting local quadratures, whereas in the fermionic theory passing to the even local algebra removes the need for a global parity twist.

The paper is organized as follows. Section~\ref{sec:history} recalls the historical background, including Landau and Summers--Werner, and fixes the Bell--CHSH operator. Section~\ref{sec:start} traces the early program and the fermionic line of research, from bumpified Haar wavelets to modular localization and even Majorana bilinears. Section~\ref{sec:bosonic} reviews the path taken in the bosonic theory, while Section~\ref{sec:signcos} presents the sign-of-cosine and finite Weyl-polynomial construction. Section~\ref{sec:fine} discusses Fine's theorem and the algebraic structure required to escape classical joint distributions. Section~\ref{sec:corrections} collects the analytic obstructions, primary-source recalculations, and disposition of every affected paper in our 2022--2026 record. Section~\ref{sec:conclusions} closes with our main lessons and outlook.

\section{A brief historical retrospective}\label{sec:history}

The historical starting point for our journey is the study of the Bell--CHSH inequality in relativistic quantum field theory during the 1980s, studied by Landau \cite{ref3} and by Summers and Werner \cite{ref4,ref5,ref6,ref7}. In this setting, Alice and Bob are assigned bounded self-adjoint observables $A_1, A_2$ and $B_1, B_2$ supported in spacelike separated spacetime regions, so that $[A_i, B_j] = 0$ for $i, j = 1, 2$ and $\|A_i\|, \|B_j\| \le 1$. One evaluates the expectation value $\omega(\mathcal{C})$ in a state $\omega$ of the Bell--CHSH operator
\begin{equation}
\mathcal{C} = A_1(B_1 + B_2) + A_2(B_1 - B_2),
\label{eq:chsh}
\end{equation}
where any local hidden-variable model with real responses in $[-1,1]$ satisfies $|\omega(\mathcal{C})| \le 2$, while quantum mechanics allows correlations up to Tsirelson's bound $|\omega(\mathcal{C})| \le 2\sqrt{2}$ \cite{ref8}. In their Journal of Mathematical Physics papers \cite{ref5,ref6}, Summers and Werner established that violations arbitrarily close to $2\sqrt{2}$ occur in the vacuum state of free bosonic and fermionic quantum field theories for complementary Rindler wedges. In their subsequent Communications in Mathematical Physics paper \cite{ref7}, they generalized these results beyond the vacuum, showing that maximal Bell correlations arise generically in relativistic quantum field theory by exploiting the type~$\mathrm{III}$ nature of local von Neumann algebras.

The mathematical pillars behind those original proofs, together with a later framework that became decisive for our constructive program, are:
\begin{itemize}
\item Algebraic Quantum Field Theory as formulated by Haag and Kastler \cite{ref9,ref10};
\item structural theorems such as the Reeh--Schlieder theorem \cite{ref11} and the Bisognano--Wichmann theorem \cite{ref12,ref13};
\item the theory of von Neumann algebras \cite{ref10} and Tomita--Takesaki modular theory \cite{ref14};
\item modular localization as developed by Brunetti, Guido, and Longo \cite{ref25}, which gives a direct framework for constructing wedge-localized one-particle wave functions.
\end{itemize}
A sharp distinction separates existence theorems from explicit local constructions. In the fermionic case, the canonical anticommutation relations (CAR) immediately show that a suitably normalized smeared Fermi field is a bounded Hermitian dichotomic operator, squaring to the identity. In the bosonic case, by contrast, the smeared scalar field is unbounded, and the general existence proofs do not by themselves supply an explicit family of local Hermitian contractions whose vacuum correlations can be computed and shown to approach $2\sqrt{2}$. That asymmetry motivated the constructive program described below.

\section{The start of the journey}\label{sec:start}

Our journey began in 2022 with a first group of works \cite{ref15,ref16,ref42,ref17} aimed at setting up Bell--CHSH tests directly in spacetime, placing Alice and Bob in causally separated regions and evaluating correlations in the Fock vacuum or in explicit squeezed states. In \cite{ref15} we introduced cosine combinations of smeared massive scalar fields, while \cite{ref16} explored a Feynman path-integral formulation and \cite{ref42} examined finite-dimensional spin systems, squeezed oscillators, and Rindler modes. In \cite{ref17}, a manifestly BRST-invariant formulation of the Bell--CHSH inequality in free Maxwell and quadratic Abelian Higgs theories was developed using two-mode squeezed states. In the same period we extended these ideas to Mermin's multipartite inequalities \cite{ref43,ref44} and to Unruh--DeWitt detectors coupled to the scalar vacuum \cite{ref45,ref46}, and collected the material in a pedagogical introduction to quantum mechanics \cite{ref47} and in our first review \cite{ref48}. Several of those early field-theoretic setups relied on global dressings, bilocal noncommuting operators, or unitary Weyl settings whose limitations became clear only later. We give a complete accounting of what survives and what must be corrected in Section~\ref{sec:corrections}.

\subsection{Bosons versus fermions}

Although the Summers--Werner theorems cover both bosonic and fermionic free fields, we soon encountered a marked practical divide between them. Because the CAR imply that a suitably normalized smeared Fermi field is automatically bounded, Hermitian, and dichotomic, the fermionic theory provides explicit candidate operators immediately. In the bosonic case, the unboundedness of a smeared scalar field makes the construction of bounded local observables far more delicate. This difference led us first to concentrate on the fermionic case, where explicit test functions in spacetime could be built and tested numerically.

\subsection{Bumpified Haar wavelets in spacetime}

In \cite{ref18}, working with massless Dirac spinor fields in $1+1$ dimensions, we constructed explicit spacetime test functions for Alice and Bob from Haar wavelets smoothed (``bumpified'') by Planck-taper windows and supported in the left and right Rindler wedges. Evaluating the smeared fermionic correlations numerically, we approached Tsirelson's bound explicitly for the first time in this program, obtaining $|\langle \mathcal{C}\rangle| \approx 2.66$ at modular parameter $\lambda = 0.7$ and $\langle \mathcal{C}\rangle \approx 2.82$ at $\lambda = 0.99$. In \cite{ref18}, Alice's and Bob's operators are the odd Hermitian smeared spinor fields themselves, which anticommute at spacelike separation. The Bell--CHSH functional carries an explicit factor of $i$ that matches the vacuum correlations of the Klein-twisted dual algebra discussed in Section~\ref{subsec:bilinears}.

Building on \cite{ref18}, Dudal and Vandermeersch developed a rigorous mathematical analysis of the same smeared Dirac functional \cite{ref19,ref20}. In \cite{ref19} they reduced the Haar-wavelet optimization to a block-Toeplitz spectral problem, proving the $K = 1$ asymptotic value $3.1105202$ (corresponding to $|\langle \mathcal{C}\rangle| \approx 2.8004$). In \cite{ref20} they combined Carleman operators in the massless case with Hankel operators in the massive case, together with an even temporal mollifier, to give a constructive proof of smooth compactly supported spacelike test functions approaching $2\sqrt{2}$ for every mass $m \ge 0$. Like \cite{ref18}, both works inherit the odd-field correlation functional and therefore rely on the same parity convention when interpreted as a commuting Bell test.

\subsection{Back to the fermionic case through modular theory}

In 2026 we returned to fermionic fields directly through Tomita--Takesaki modular theory and modular localization \cite{ref25}, guided by the Bisognano--Wichmann identification of the wedge modular group with Lorentz boosts \cite{ref12,ref13}. A modular rapidity framework was laid out for scalar fields in \cite{ref21}, where the modular exposition stands while the bosonic violation claims are withdrawn in Section~\ref{sec:corrections}. We then applied modular localization to massive and massless Majorana fields in complementary wedges in \cite{ref23,ref24}. In both versions of \cite{ref23} and in \cite{ref24}, the odd right-wedge Majorana operators $\mathcal{A}(f) = \psi(f)/\|f\|$ are paired with explicit Klein-transformed left-wedge observables $\mathcal{B}(g) = i\Gamma\mathcal{A}(g)$, where $\Gamma = (-1)^N$ is the fermion-parity operator and $N$ counts fermion number. This yields exact cross-commutativity $[\mathcal{A}(f), \mathcal{B}(g)] = 0$ and a master spectral functional approaching $2\sqrt{2}$ smoothly, reaching $2.82842$ for narrow Gaussian rapidity weights in \cite{ref23} and arbitrary precision via semi-analytic weights in \cite{ref24}.

The modular viewpoint also extends beyond wedges. Following the work of Hislop and Longo \cite{ref41}, who identified the modular flow of double-cone algebras for free massless fields with conformal transformations, one of us converted the conformal modular flow of a chiral massless Majorana field in a double cone into translations of a rapidity-like variable \cite{ref26}. An explicit family of Gaussian profiles yields double-cone values rising from $2.154967$ at $\sigma = 0.5$ to $2.828340$ at $\sigma = 0.005$, obeying the asymptotic expansion $2\sqrt{2}[1 - (\pi^2/8)\sigma^2 + O(\sigma^4)]$ as $\sigma \to 0^+$. As noted in Section~\ref{subsec:other}, the published text of \cite{ref26} needs two convention repairs—a swap of $s$ and $s^\dagger$ and an extra factor $-i$ in the printed CHSH operator—while its double-cone functional and asymptotic limit stand intact.

\subsection{The use of Majorana bilinears}\label{subsec:bilinears}

Even with the explicit Klein transformation $\mathcal{B}(g) = i\Gamma\mathcal{A}(g)$ in place, an important conceptual distinction remains. A smeared Majorana field is intrinsically an odd fermionic operator: fields localized in spacelike separated regions anticommute, and the Klein twist restores mutual commutativity only by inserting the global fermion-parity operator $\Gamma = (-1)^N$. A bare odd field, an odd field placed in the twisted commutant, and an even observable belonging to the original local algebra carry distinct operational meanings. This distinction motivated our shift from odd fields to dichotomic observables inside the even sector of the fermionic algebra.

Even Majorana bilinears supply exactly such observables \cite{ref27}. Suitably normalized products of two Majorana operators localized in the same wedge, multiplied by $i$, define Hermitian dichotomic operators that are even under fermion parity. They therefore commute genuinely across spacelike separation without invoking any global Klein transformation. In \cite{ref27}, combining compact modular-frequency seeds of width $a$ with an auxiliary mode separated by $d$ generates commuting local Pauli algebras inside the left and right wedges. Their vacuum planar correlations obey $S_{\mathrm{planar}} = 2\sqrt{2}\,G(a)F(a,d)$, where both factors tend to $1$ analytically along $d = \rho a$ ($\rho \ge 1$) as $a \downarrow 0$. For the finite-width choice $a = d = 0.04$, direct evaluation gives $2.77241$ for planar settings and $2.80004$ after optimizing the settings within the local Pauli algebras. Thus the move from Majorana fields to Majorana bilinears placed our explicit near-Tsirelson construction strictly inside the commuting even local algebras of the vacuum. These bilinears also connect naturally with Majorana edge modes in Kitaev's chain \cite{ref28} and multi-Majorana nanowire protocols \cite{ref29}, motivating further study without yet constituting an experimental realization.

\section{What about the bosonic case?}\label{sec:bosonic}

The bosonic side of the journey followed a less direct path. Because the smeared real scalar field $\phi(f)$, obtained by smearing the field with a real test function $f$, is unbounded, we initially tested several candidate families through analytic estimates and spacetime numerical simulations. These fell into two main classes: unitary Weyl operators $W(f) = e^{i\phi(f)}$ used directly or Hermitized after multiplying Alice and Bob \cite{ref30,ref31,ref32,ref34,ref44,ref21}, and bounded Hermitian functions of a single smeared field, including positive filters such as $1/\cosh\phi(f)$, $1/(1+\phi(f)^2)$, and $e^{-\phi(f)^2}$ \cite{ref37,ref48}, sign functions deformed by Weyl unitaries \cite{ref35}, and Gaussian-regulated linear fields \cite{ref21}. Parallel works modified the setup itself: coupling the scalar field to an entangled auxiliary quantum-mechanical system \cite{ref33}, building reflections from the global vacuum projector combined with Weyl operators \cite{ref36}, or replacing the vacuum by non-Gaussian cat states \cite{ref49,ref38}.

Despite these efforts, none of these constructions produced a genuine approach to Tsirelson's bound, including the large values reported in \cite{ref37} and the regulated family of \cite{ref21}. Part of the challenge was numerical, since spacetime integrals involve the oscillatory Pauli--Jordan and Hadamard functions and compactly supported test functions require careful handling. But the decisive obstacle was structural, and Section~\ref{sec:corrections} shows why each of these bosonic routes failed. For unitary settings, whose outcomes are unit phases, the classical and quantum bounds of the Bell--CHSH combination coincide at $2\sqrt{2}$ (and at $4$ for three-party Mermin tests), so values between $2$ and $2\sqrt{2}$ witness no violation of local realism. For bounded functions of a single smeared field, every regular quasifree state admits a classical Gaussian hidden-variable model bounding the correlator by $2$, while uncentered combinations of four positive contractions obey the same bound $2$ in every quantum state. Global vacuum projectors leave the local algebra and fail operator cross-commutation, auxiliary entangled qubits supply the violation themselves without witnessing vacuum entanglement, and the specific cat-state configuration of \cite{ref38} cancels its mixed correlators identically.

Before arriving at the finite Weyl-polynomial construction of Section~\ref{sec:signcos}, we also explored bosonization in $1+1$ dimensions using normal-ordered chiral vertex operators \cite{ref22}, aiming to transfer the Majorana construction into the scalar theory. Upon closer inspection, the realization printed in \cite{ref22} does not close the bosonic problem. At the fermion point $\alpha^2 = 4\pi$, the vertex operators carry soliton charge outside the neutral scalar Fock space and obey anticommutation relations. In addition, omitting left/right cocycles spoils operator-level dichotomy, and the displayed two-point function contains a phase inconsistency contradicting positivity, as detailed in Section~\ref{subsec:other}. These setbacks forced the choice of genuinely local bosonic observables to the center of our work.

\section{The operator sign of cosine of the smeared field}\label{sec:signcos}

A useful intermediate step was recognizing that the sign function converts an unbounded smeared scalar field $\phi(f)$ into a bounded Hermitian dichotomic operator. Our first attempt along these lines used $\operatorname{sign}(\phi(f))$ deformed by Weyl unitaries in the vacuum \cite{ref35}, and we also evaluated $\operatorname{sign}(\phi(f))$ in a right-wedge cat state \cite{ref38}. As Section~\ref{sec:corrections} shows, neither reported value survives. In \cite{ref35}, Weyl conjugation merely translates the argument of $\phi(f)$, leaving the vacuum supremum equal to $2$. In \cite{ref38}, even though the cat state is non-Gaussian, the paper's orthogonal test-function basis forces the two mixed correlators to cancel identically, so $|\langle \psi|\mathcal{C}|\psi\rangle| \le 2$ and its published limiting integral $\mathcal{J}(\alpha)$ vanishes for all parameters. What those attempts left us with was the sign function as a building block, to be combined with an algebraic structure that leaves the single-quadrature functional calculus.

That ingredient turned out to be the periodic dichotomic operator built from the sign of the cosine of the smeared scalar field \cite{ref39},
\begin{equation}
S_\infty(h) = \operatorname{sign}(\cos\phi(h)),
\label{eq:signcos}
\end{equation}
where $h$ is a real test function and the sign function is assigned a fixed value $\pm 1$ at the zeros of $\cos x$. For any nonzero real test function $h$ of the free scalar field, $\phi(h)$ has purely continuous spectrum, so the discrete set of zeros has spectral measure zero and $S_\infty(h)$ is strictly Hermitian and dichotomic, $S_\infty(h)^\dagger = S_\infty(h)$ and $S_\infty(h)^2 = 1$. Its decisive feature is that the Fourier series of $\operatorname{sign}(\cos x)$ contains only odd harmonics,
\begin{equation}
\operatorname{sign}(\cos x) = \frac{4}{\pi}\sum_{k=0}^{\infty}\frac{(-1)^k}{2k+1}\cos\big((2k+1)x\big),
\label{eq:fourier}
\end{equation}
holding pointwise away from the zeros $x \in \tfrac{\pi}{2} + \pi\mathbb{Z}$ and in $L^2$ with respect to the spectral measure of $\phi(h)$. For any two real smearing functions $f$ and $g$ with canonical commutator $[\phi(f), \phi(g)] = i\sigma(f, g)$, where $\sigma(f, g)$ is the smeared Pauli--Jordan symplectic form, and any integers $m, n$, the Weyl relations read
\begin{equation}
e^{im\phi(f)}e^{in\phi(g)} = e^{-imn\sigma(f,g)}e^{in\phi(g)}e^{im\phi(f)}.
\label{eq:weylrel}
\end{equation}
Whenever $\sigma(f, f')$ is an odd multiple of $\pi$, say $\sigma(f, f') = \pi$, the phase factor $e^{-imn\pi}$ equals $-1$ for all odd integers $m, n$. This yields anticommuting local operators within a single wedge while preserving exact commutativity across spacelike separation where $\sigma(f, g) = 0$.

The Bell--CHSH settings of \cite{ref39} are assembled from these anticommuting pairs, and the mixing inside Bob's settings is what carries the construction past the quasifree obstruction. In practice, the series \eqref{eq:fourier} is replaced by a finite normalized Fej\'er trigonometric polynomial $p$ containing only odd harmonics and satisfying $|p(x)| \le 1$, so that each axis observable $S(h) = p(\phi(h))$ is a finite Hermitian polynomial in Weyl operators with $\|S(h)\| \le 1$. Choosing real test functions $f, f'$ in Alice's wedge and $g, g'$ in Bob's wedge with $\sigma(f, f') = \sigma(g, g') = \pi$, so that $S(f)$ anticommutes with $S(f')$ and $S(g)$ with $S(g')$, the four local Hermitian settings of \cite{ref39} take the form
\begin{equation}
A_1 = S(f),\qquad A_2 = S(f'),\qquad B_1 = \frac{S(g) + S(g')}{\sqrt{2}},\qquad B_2 = \frac{S(g) - S(g')}{\sqrt{2}},
\label{eq:settings}
\end{equation}
where anticommutation of $S(g)$ and $S(g')$ removes the cross terms in the square, giving $B_1^2 = B_2^2 = \tfrac{1}{2}[S(g)^2 + S(g')^2] \le 1$ so that $B_1$ and $B_2$ remain contractions. Each of Alice's settings is a function of a single smeared field, while each of Bob's settings mixes two noncommuting smeared fields in his wedge. That single-setting mixing is essential: had all four settings been of the form \eqref{eq:signcos}, their vacuum correlations would still admit a Gaussian local hidden-variable model and could not exceed $2$, even with anticommuting local axes. At finite polynomial degree the settings \eqref{eq:settings} are contractions, which suffice for the standard CHSH inequality and binary POVM readouts. The strictly dichotomic operators \eqref{eq:signcos}, together with dichotomic combinations $B_1^2 = B_2^2 = 1$, are recovered in the strong operator topology as the degree goes to infinity.

Because each axis operator is a finite Weyl polynomial, the vacuum correlation functions are exact finite sums. Using compactly supported modular packets in \cite{ref39}, six Weyl terms per axis yield a vacuum Bell--CHSH value of $2.14885$, and a normalized Fej\'er polynomial of degree $511$ yields $2.80027$, within one percent of $2\sqrt{2}$. The supremum over the family is $2\sqrt{2}$, although no finite-degree member attains it \cite{ref39}. Combined with modular localization, this construction gives an explicit, essentially analytic scalar-vacuum route to near-maximal violations.\footnote{In a related construction for a free scalar field, T. Newton and S. P. Sorella, \emph{Searching for Bell-CHSH-Violating Bose Operators}, \href{https://arxiv.org/abs/2609.05685v2}{arXiv:2609.05685v2}, use affine reflections of a local quadrature to obtain a Bell--CHSH value of approximately $2.06$.}

\section{Fine's theorem and the role of local algebraic structure}\label{sec:fine}

A central conceptual lesson of our journey is that constructing bounded, Hermitian, dichotomic local operators is only half of the problem. Even when every local setting has spectrum $\{\pm 1\}$ and commutes across spacelike separation, the four pairwise correlations generated in a given state may still admit a joint classical probability distribution, in which case they obey all Bell--CHSH inequalities and cannot exceed $2$. Fine's theorem \cite{ref40} makes this equivalence sharp: in the standard four-setting CHSH scenario, satisfaction of the complete family of Bell--CHSH inequalities is equivalent to the existence of a single joint probability distribution whose marginals reproduce the observed pairwise statistics. The obstruction resides in the joint structure of the correlations generated by the state and observables together.

In our bosonic work, recognizing how easily a family of dichotomic operators falls back into a joint classical description explained why several natural choices failed. Section~\ref{subsec:singlefield} proves the exact mechanism for regular quasifree states: whenever each of the four settings is a bounded real function of a single smeared scalar field, the symmetrized Hadamard covariance defines a four-dimensional auxiliary Gaussian law. Applying the four response functions to that Gaussian vector gives the joint law of the outcomes. In the dichotomic case this law is supported on at most sixteen outcome strings. Even if Alice chooses two test functions $f_1, f_2$ with $\sigma(f_1, f_2) = \pi$ so that her two settings $S_\infty(f_1)$ and $S_\infty(f_2)$ anticommute, and Bob likewise chooses anticommuting single-field settings $S_\infty(g_1)$ and $S_\infty(g_2)$, all four vacuum correlations are still reproduced by the same four-dimensional Gaussian hidden-variable model and remain bounded by $2$. Noncommutativity between Alice's two settings is necessary, but in a quasifree scalar state it is still insufficient if each individual setting depends on only one linear quadrature.

Our two surviving free-field constructions escape this joint-distribution trap in complementary ways. In the scalar vacuum \cite{ref39}, the symplectic condition $\sigma(g, g') = \pi$ ensures that Bob's two axis operators anticommute, and forming the linear combinations $B_1, B_2$ in \eqref{eq:settings} mixes two noncommuting smeared fields inside each individual setting while preserving $\|B_j\| \le 1$. In the fermionic vacuum \cite{ref27}, even Majorana bilinears belong to the even local CAR algebra and generate genuine commuting local Pauli algebras whose correlations cannot be reduced to a single bosonic quadrature distribution. Thus the constructive task has two inseparable halves: building bounded Hermitian observables inside the commuting local algebras, and organizing their modular and symplectic structure so that at least one party's settings leave the single-quadrature Gaussian class.

\section{Corrections to our earlier results}\label{sec:corrections}

Several of the obstacles described above turned out to be sharper than we recognized when the corresponding papers were written, and a substantial part of our 2022--2026 published record contains claims that do not hold. Because many of these results fail for a small number of shared mathematical reasons, we collect the complete set of corrections here in one place. We present the elementary analytic arguments, report independent parameter-level recalculations where relevant, and record in Table~\ref{tab:corrections} the disposition of every affected paper.

\subsection{Single-quadrature settings and positive contractions}\label{subsec:singlefield}

Consider a regular quasifree state $\omega$ of the free scalar field, such as the vacuum or a thermal equilibrium state, together with four real test functions $f_1, f_2$ supported in Alice's region and $g_1, g_2$ supported in Bob's spacelike separated region. Suppose first that $\omega$ is centered, $\omega(\phi(h)) = 0$, and that each of the four settings is a bounded real function of a single smeared field,
\begin{equation}
A_i = F_i\big(\phi(f_i)\big),\qquad B_j = G_j\big(\phi(g_j)\big),\qquad i,j = 1,2,
\label{eq:singlefield}
\end{equation}
where $F_i$ and $G_j$ are real Borel functions bounded by one in absolute value. Nothing is assumed about the commutator of $\phi(f_1)$ with $\phi(f_2)$, or of $\phi(g_1)$ with $\phi(g_2)$. We show that the four correlations $\omega(A_i B_j)$ are reproduced by a local hidden-variable model, so that $|\omega(\mathcal{C})| \le 2$. To see this, introduce the smeared Hadamard two-point form of the state,
\begin{equation}
H(h,h') = \tfrac{1}{2}\,\omega\big(\phi(h)\phi(h') + \phi(h')\phi(h)\big),
\label{eq:hadamard}
\end{equation}
which is the real part of the positive sesquilinear form defining the one-particle structure of $\omega$. Its $4 \times 4$ matrix on $(f_1, f_2, g_1, g_2)$ is real, symmetric, and positive semidefinite. There therefore exists a centered classical Gaussian random vector $(X_1, X_2, Y_1, Y_2)$ with this covariance matrix, $X_i$ corresponding to $f_i$ and $Y_j$ to $g_j$. For each fixed pair $(i, j)$, the spacelike separated Weyl unitaries $e^{is\phi(f_i)}$ and $e^{it\phi(g_j)}$ commute, so the unbounded self-adjoint generators $\phi(f_i)$ and $\phi(g_j)$ commute strongly and possess a joint spectral measure. In a regular centered quasifree state, that spectral measure is the bivariate centered Gaussian with covariances $H(f_i, f_i)$, $H(g_j, g_j)$, and $H(f_i, g_j)$, the antisymmetric commutator dropping out because the operators commute. That bivariate Gaussian is precisely the law of $(X_i, Y_j)$, and therefore
\begin{equation}
\omega(A_i B_j) = \mathbb{E}\big[F_i(X_i)\,G_j(Y_j)\big]\qquad\text{for all four pairs }(i,j),
\label{eq:lhv}
\end{equation}
where $\mathbb{E}$ denotes expectation over the classical Gaussian vector. Because Alice's response $F_i(X_i) \in [-1,1]$ depends only on her setting and Bob's response $G_j(Y_j) \in [-1,1]$ depends only on his, \eqref{eq:lhv} is a local hidden-variable model. The elementary direction of Fine's theorem \cite{ref40} then yields $|\omega(\mathcal{C})| \le 2$.

The argument holds for any mass, smearing profile, spacetime region, and test-function rescaling, all of which enter solely through the covariance form \eqref{eq:hadamard}. It also holds for any non-centered regular quasifree state and any scalar shifts of the arguments of $F_i$ and $G_j$: a coherent displacement changes only the mean of the Gaussian vector, and constant shifts of the arguments simply replace $F_i, G_j$ by shifted real Borel functions still bounded by one. In particular, the obstruction covers the vacuum and every thermal equilibrium state of the free field equally. Conceptually, \eqref{eq:lhv} is the algebraic field-theoretic, Hadamard-covariance formulation of a phase-space mechanism going back to Bell \cite{ref50}, who observed that the non-negative Wigner function of a Gaussian state supplies a local hidden-variable model for rotated quadrature measurements. In quantum optics, Banaszek and W\'odkiewicz \cite{refBW98,refBW99} showed how displaced parity and photon-counting observables bypass that obstruction by mixing quadratures in phase space, and Revzen, Mello, Mann, and Johansen \cite{refRevzen05} formalized the boundary in terms of observables whose Weyl symbols stay inside their spectrum. Bartlett, Sanders, Braunstein, and Nemoto \cite{refBSBN02} together with Mari and Eisert \cite{refME12} placed Gaussian states and Wigner-positive quadrature measurements within general classical simulation frameworks. Working directly from the finite Hadamard covariance \eqref{eq:hadamard} avoids introducing a Darboux basis or finite-dimensional phase-space Wigner density on the infinite-dimensional CCR algebra, and makes two QFT consequences immediate. First, conjugating a single-field setting by a Weyl unitary cannot escape \eqref{eq:lhv}: the Weyl relation \eqref{eq:weylrel} implies $e^{i\alpha\phi(g)}\phi(f)e^{-i\alpha\phi(g)} = \phi(f) + \alpha\sigma(f,g)$ for every real $\alpha$, and unitary covariance of the Borel functional calculus yields
\begin{equation}
e^{i\alpha\phi(g)}\,F\big(\phi(f)\big)\,e^{-i\alpha\phi(g)} = F\big(\phi(f) + \alpha\,\sigma(f,g)\big),
\label{eq:shift}
\end{equation}
which remains a bounded function of the same smeared field with a translated argument. Second, escaping \eqref{eq:lhv} requires either leaving the quasifree state class or mixing noncommuting smeared fields inside at least one party's individual settings, as Bob does in \eqref{eq:settings}.

When all four settings are positive contractions, $0 \le A_1, A_2 \le I$ and $0 \le B_1, B_2 \le I$ with $[A_i, B_j] = 0$, an even stronger state-independent operator bound holds for the uncentered Bell--CHSH operator \eqref{eq:chsh}. Direct expansion gives the operator identities
\begin{equation}
2I - \mathcal{C} = (I - A_1)(I + B_2) + (A_1 + A_2)(I - B_1) + (I - A_2)(I - B_2) \ge 0,
\label{eq:posbound}
\end{equation}
and $\mathcal{C} + I = A_1 B_1 + A_1 B_2 + A_2 B_1 + (I - A_2 B_2) \ge 0$, where $I - A_2 B_2 = (I - B_2) + (I - A_2)B_2 \ge 0$ and every term is a product of commuting positive operators. Thus $-I \le \mathcal{C} \le 2I$ holds sharply in every quantum state, Gaussian or non-Gaussian, on any Hilbert space. Note that when scales vary independently, setting $A_1 = A_2 = B_1 = I$ gives $\mathcal{C} = 2I$ for any $B_2$, while recoding positive effects into $\pm 1$ observables via $2A_i - I$ defines a different correlation functional.

These two results rule out four published scalar constructions. In \cite{ref37}, each filter class uses one of the positive single-field functions $1/\cosh\phi(f)$, $1/(1+\phi(f)^2)$, or $e^{-\phi(f)^2}$ on all four settings, so both \eqref{eq:lhv} and \eqref{eq:posbound} bound its uncentered CHSH expectation by $2$. Direct evaluation of the rational filter $1/(1+\phi^2)$ at the modular parameters of the public preprint \cite{ref37}, cross-checked by conditional Voigt and positive Laplace integrals, gives $S = 1.198722$ in place of the reported $2.723$. For the diamond example reporting $2.752$, the four quoted field overlaps admit no common four-vector Gram matrix at all: the two admissible intervals for Alice's inner product $\langle u_1, u_2\rangle$ are $[-0.329945, 0.329945]$ and $[0.374811, 0.951573]$, leaving a gap of $0.044866$ and violating the necessary four-angle inequality by $0.04402$ radians even under maximally favorable rounding of $0.0005$. The same positive-filter obstruction refutes Section~5.5 of our earlier review \cite{ref48}, whose plotted region above $2$ for $(1+\phi(h)^2)^{-1}$ contradicts the exact ceiling $2$ of its displayed integral. In \cite{ref35}, the settings are sign functions conjugated by Weyl unitaries, so by \eqref{eq:shift} they reduce to four shifted signs whose pair correlation is known in closed form,
\begin{equation}
\mathbb{E}\big[\operatorname{sign}(X + c)\operatorname{sign}(Y + d)\big] = 4N_2(c, d; \rho) - 2N(c) - 2N(d) + 1,
\label{eq:twosigns}
\end{equation}
where $X$ and $Y$ are standard Gaussian variables with correlation $\rho$, $c$ and $d$ are the standardized real shifts, $N(c)$ is the standard normal cumulative distribution function, and $N_2(c, d; \rho)$ is the bivariate normal cumulative distribution function. Maximizing over all shifts and over every admissible Gram correlation matrix gives $2$. Direct evaluation of \eqref{eq:twosigns} at the published parameters of Eq.~(59) in \cite{ref35} gives $(1.000000, 0.663260, 1.000000, 0.663260)$ and $S = 2.000000000000$, ruling out the reported $2.02034$; independently, the printed Fourier expansion Eq.~(58) of \cite{ref35} carries a sign inconsistent with its own zero-shift limit. Although optimizing against under-resolved numerical quadrature of a discontinuous integrand can produce spurious values a few hundredths above $2$, we have not reconstructed the archived notebooks behind the specific numbers printed in \cite{ref35} and \cite{ref37}. Finally, in Section~4.1.2 of \cite{ref21}, the scalar family $A_\epsilon(f) = 2^{1/4} X e^{-\epsilon X^2}$ (with $X$ a rescaled smeared field) is bounded for fixed $\epsilon > 0$ and has exact operator norm $\|A_\epsilon(f)\| = 2^{-1/4}/\sqrt{e\epsilon}$, which diverges as $\epsilon \to 0^+$. Whenever the unrescaled correlator exceeds $2$, the operator norm already exceeds $2$, and dividing by $\|A_\epsilon(f)\|$ leaves a single-field contraction whose limiting-branch maximum is $2e/(3\sqrt{3}) \approx 1.046 < 2$.

\subsection{Unitary settings in Bell--CHSH and Mermin tests}\label{subsec:unitary}

When the settings are unitary non-self-adjoint operators, as for the bare Weyl operators $W(f) = e^{i\phi(f)}$ employed directly in \cite{ref31,ref32,ref34,ref44,ref21,ref48}, the measurement outcomes are complex phases on the unit circle and the classical bound of the Bell--CHSH combination is no longer $2$. That phase bound, $2\sqrt{2}$, was already derived in \cite{ref31}. But \cite{ref31} then argued that the classical threshold returns to $2$ whenever the four averaged correlations are real, and that reduction fails. The standard bound $2$ relies on real local response functions taking values in $[-1,1]$, whereas reality of the averaged correlators does not constrain individual hidden-variable outcomes to be real. A shared hidden variable can pair conjugate complex strategies so that every average is real while the combination reaches $2\sqrt{2}$. Explicitly, let $\lambda = \pm 1$ take each value with probability one half, define Alice's and Bob's local phase responses by $a_i(1) = \alpha_i$, $a_i(-1) = \bar{\alpha}_i$, $b_j(1) = \beta_j$, and $b_j(-1) = \bar{\beta}_j$, and choose
\begin{equation}
\alpha_1 = e^{-i\pi/4},\qquad \alpha_2 = e^{i\pi/4},\qquad \beta_1 = 1,\qquad \beta_2 = i.
\label{eq:phases}
\end{equation}
Each response depends only on the party's setting and on $\lambda$, and every correlation $\mathbb{E}[a_i b_j] = \mathrm{Re}(\alpha_i \beta_j)$ is real, equal to $1/\sqrt{2}$ for $(1,1), (1,2), (2,1)$ and to $-1/\sqrt{2}$ for $(2,2)$, giving
\begin{equation}
\mathbb{E}[a_1 b_1] + \mathbb{E}[a_1 b_2] + \mathbb{E}[a_2 b_1] - \mathbb{E}[a_2 b_2] = 2\sqrt{2}.
\label{eq:phasebound}
\end{equation}
The quantum expectation value cannot exceed this number in any state $\omega$. Passing to the GNS representation of $\omega$ with cyclic unit vector $\psi$—which covers pure, mixed, and local type~$\mathrm{III}$ QFT states uniformly—the Cauchy--Schwarz inequality and unitarity of $A_i, B_j$ give
\begin{equation}
\begin{aligned}
\big|\langle\psi|A_1(B_1 + B_2) + A_2(B_1 - B_2)|\psi\rangle\big|
&\le \|(B_1 + B_2)\psi\| + \|(B_1 - B_2)\psi\| \\
&\le \big(2\|(B_1 + B_2)\psi\|^2 + 2\|(B_1 - B_2)\psi\|^2\big)^{1/2} = 2\sqrt{2},
\end{aligned}
\label{eq:unitarybound}
\end{equation}
where the final equality uses the parallelogram law $\|(B_1 + B_2)\psi\|^2 + \|(B_1 - B_2)\psi\|^2 = 2\|B_1\psi\|^2 + 2\|B_2\psi\|^2 = 4$. Thus for unitary settings the classical and quantum bounds coincide at $2\sqrt{2}$, and no value of this combination can witness a violation of local realism. In fact, in a quasifree state bare Weyl operators $e^{i\phi(f)}$ are simultaneously phase-valued and single-quadrature, so their correlations already come from a classical phase-valued Gaussian model.

The same collapse affects unitary Mermin tests. For the three-party combination $M_3 = a_1 b_1 c_2 + a_1 b_2 c_1 + a_2 b_1 c_1 - a_2 b_2 c_2$ with unit-modulus complex outcomes, assigning $a_1 = b_1 = c_1 = e^{-i\pi/6}$ and $a_2 = b_2 = c_2 = e^{i\pi/3}$ makes every signed term equal to $+1$ (real). A deterministic local phase strategy therefore already saturates the algebraic bound $4$.

These bounds withdraw the violation claims of every bare-Weyl paper in our trajectory. Specifically, the reported values lie inside the classical phase range for \cite{ref31} ($2.19$ and $2.189$), \cite{ref32} (Table~I spanning $2.00148$--$2.13046$ across six masses), and \cite{ref34} (Table~1 entries $2.067$, $2.071$, and $2.103$ in causal diamonds). The same holds for the Weyl branches of \cite{ref21} (Sec.~3, where $2.295$ was claimed while the printed formula yields $|S| < 2 + 3 \times 10^{-14}$ for all real $\eta,\eta'$ with the printed profiles, and Sec.~4.1.1 reporting $2.3244$) and for the Weyl sections of our 2025 review \cite{ref48} ($2.14931$ in Sec.~5.4 and $2.034$--$2.045$ in Sec.~6). In \cite{ref30}, Weyl products are Hermitized after combining Alice and Bob into $\cos(\phi(f) + \phi(g)) = \cos\phi(f)\cos\phi(g) - \sin\phi(f)\sin\phi(g)$, which is a bilocal difference of two products instead of a single product $A_i B_j$ of local Hermitian contractions. Its classical bound is likewise $2\sqrt{2}$, so the plotted surfaces in Fig.~1 of \cite{ref30} (no numbers are tabulated; the displayed formula reaches $2.152$ at $\lambda = 0.5$ and $2.191$ at $\lambda = 0.99$) establish no violation. In \cite{ref44}, bare unitary Weyl operators are inserted into CHSH and Mermin $M_3$ against the dichotomic threshold $2$, whereas the true unitary Mermin bound is $4$ (a recalculation on the published Fig.~1 slice gives $2.1239$, and Eq.~(58) gives a limiting supremum of $2.1906$). In addition, the third party's test functions in \cite{ref44} are placed in the same right wedge as Alice and factorize out of the three-party correlator.

\subsection{Locality, operator-algebra, cat-state, and detector corrections}\label{subsec:other}

Auditing the remaining primary sources from 2022--2026 identifies four further classes of corrections that must be recorded alongside Sections~\ref{subsec:singlefield} and~\ref{subsec:unitary}.

First, several early constructions violate spacetime locality, commutativity across parties, or vacuum-entanglement attribution. In \cite{ref15}, the cosine operators combine fields from both spacetime regions $\Omega_A$ and $\Omega_B$ and fail to commute across parties ($[A, B] \neq 0$ from timelike separation within each region). Their reported values $2.029$--$2.03$ drop to $2$ once $[A, B] = 0$. In \cite{ref16}, the prepared two-mode squeezing calculation survives, while conjugating mode operators by a global two-mode squeezer does not yield local vacuum observables. In addition, Section~3's universal contour evaluation $\Delta_F(h,h) = -i\|h\|^2$ fails off shell (for instance on $h = (\Box + m^2)k$, whose on-shell norm vanishes while its off-shell Feynman pairing is nonzero). Likewise, in \cite{ref43} the finite-dimensional quantum-mechanical Mermin demonstrations stand, while the QFT vacuum claims rely on conjugating by a global multipartite entangling unitary on a product Fock vacuum. In \cite{ref36}, the reflections $W_f^\dagger(I - 2P_\Omega)W_f$ built from the global vacuum projector $P_\Omega = |0\rangle\langle 0|$ are nonlocal: if $P_\Omega$ belonged to a local wedge or diamond algebra with separating vacuum $\Omega$, then $(I - P_\Omega)\Omega = 0$ would force $P_\Omega = I$. Two displaced reflections on distinct coherent rays with overlap $c$ have commutator norm $4|c|\sqrt{1 - |c|^2} > 0$, so operator cross-commutation fails generically even when its vacuum expectation value vanishes, which is all \cite{ref36} checks. In \cite{ref33} (repeated in Section~5.4.1 of \cite{ref48}), coupling Weyl operators to maximally entangled auxiliary qubits on $\mathcal{H}_{\mathrm{QFT}} \otimes \mathcal{H}_{AB}$ produces legitimate local Hermitian dichotomic observables on the enlarged system and a composite value $2.14931 > 2$. Replacing the QFT vacuum by classical shared Gaussian quadrature noise reproduces $2.14931$ identically (and a deterministic classical field reaches $2\sqrt{2}$). The composite violation does not certify field entanglement. In the separate Section~5 counterexample, retaining the auxiliary qubit singlet and placing only the spin-$1$ pair in $|0,0\rangle$ leaves the qubit measurements and allows $2\sqrt{2}$. In the two-oscillator quantum-mechanical note \cite{ref49}, the printed definitions use the joint two-mode vacuum projector (making $[A, B] \neq 0$), carry exponent errors, and set $z = z' = w = w' = 1$ (where $A = A', B = B'$ forces $|\langle \mathcal{C}\rangle| \le 2$). Replacing them by local single-mode displaced vacuum projectors and four distinct settings on the odd cat state yields a quantum-mechanical value of magnitude $2.74330$. In this recalculation the odd cat has coherent amplitude $a=0.416$, and the real coherent labels of the local reflections are $(-0.191,0.612)$ for Alice and $(-0.190,0.611)$ for Bob.

Second, the chiral vertex-operator bosonization of \cite{ref22} fails at the operator level as printed. Its displayed smeared two-point function yields $\langle 0|W^\alpha(f)^2|0\rangle = -i$ for a normalized real test function, contradicting positivity of the square of a self-adjoint operator. At the fermion value $\alpha^2 = 4\pi$, the vertex operators carry nonzero charge outside the neutral bosonic Fock space and obey anticommutation relations. Omitting left/right Klein cocycles causes the two chiral pieces to commute, destroying operator dichotomy and giving operator norm $(\|f_R\| + \|f_L\|)/(\|f_R\|^2 + \|f_L\|^2)^{1/2} > 1$ whenever both chiral components are nonzero. A valid bosonic realization along these lines would require consistent two-point phases, a charge-sector and zero-mode prescription, cocycles, and an explicit identification of the commuting local observable algebras.

Third, the non-Gaussian cat-state construction of \cite{ref38} does not violate the Bell--CHSH inequality in the basis and displacement chosen there, even though the state lies outside Section~\ref{subsec:singlefield}. Writing the scaled imaginary error functions in the limiting integral $\mathcal{J}(\alpha)$ of \cite{ref38} in terms of Dawson's function $F(x) = \frac{1}{2}\int_0^\infty e^{-t^2/4}\sin(xt)\,dt$, regulating the $k$-integral by $e^{-\epsilon k}$, and applying dominated convergence gives
\begin{equation}
\mathcal{J}(\alpha) = \sqrt{\pi}\int_0^\infty e^{-t^2/4}\big[e^{\alpha^2}\cos(\alpha t) - 1\big]\,dt = 0
\label{eq:catzero}
\end{equation}
identically for every real $\alpha$, so the limiting correlator equals $2$ whenever the cat state is normalizable. Stable numerical evaluation of the finite-cutoff integral using Eq.~(28) of \cite{ref38}, with $\operatorname{erfi}$ in all three terms at $\alpha = 0.2, \sigma = \pi$ gives $2.0000704$ at cutoff $\Delta = 10^4$ and $2 + 7.04 \times 10^{-11}$ at $\Delta = 10^{10}$, refuting the published stability entries $2.01293$ and $2.01313$ as well as the headline value $2.012$. At finite modular parameter $\lambda < 1$, the mixed field covariances $H(f,g')$ and $H(f',g)$ vanish in the stipulated orthogonal basis. The mixed sign correlations can be nonzero individually. Interchanging the two mixed pairs preserves Alice's overlap with $h \propto f + f'$ while reversing Bob's, and oddness of Bob's sign operator forces $E_{12} + E_{21} = 0$, leaving $|\langle\psi|\mathcal{C}|\psi\rangle| = |E_{11} - E_{22}| \le 2$ for all $(\lambda, \alpha, \sigma)$. Whether other cat displacements or rotated local settings achieve a genuine violation remains an open calculation.

Fourth, three remaining papers require targeted corrections to mode sums, detector channels, and fermionic conventions. In \cite{ref42}, the finite-dimensional quantum-mechanical sections stand (with a spacetime-locality caveat on smeared creation operators in Section~4), while Section~5's unnormalized sum $\sum_i \operatorname{sech}(\omega_i/2T)$ over Rindler modes can exceed one with two low-frequency modes. Multiplication by $2\sqrt{2}$ then gives a CHSH expression above the Tsirelson bound. In the spin-$1$ Unruh--DeWitt detector study \cite{ref46}, pure dephasing couples commuting spacelike field variables to $J_A^z$ and $J_B^z$, producing a probability mixture of products of local spin rotations. By convexity and local-unitary invariance, this channel cannot raise the optimized CHSH value above the uncoupled singlet value $\frac{2}{3}(1 + 2\sqrt{2}) \approx 2.55228$. At $\lambda=0.28$ and $\eta=0.5$, direct density-matrix evaluation gives $1.78950$ for the singlet with fixed outer-level settings. The aligned state gives $2/3$ with those settings and $1.03302$ with Bob's angles exchanged. The value $2.59851$ comes from reevaluating the printed formula at this point. Adjacent-level settings on the dephased singlet still give $2.44139$, a lower bound on the optimized value. In the spin-$1/2$ detector paper \cite{ref45}, the dephasing result stands while the separate delta-pulse formula omits a factor of two on the mixed correlation term, giving $0.10030$ against the exact $0.20059$ on the isolated pair term at $\eta = 0.5, \lambda = 0.28$. Finally, in the double-cone Majorana paper \cite{ref26}, the printed CHSH operator retains an extra factor $-i$ after declaring the cross-pairs self-adjoint and commuting, making it anti-Hermitian, and the sign in $\delta^{1/2}$ swaps $s$ and $s^\dagger$ (swapping the double cone with its causal complement). Correcting those two conventions leaves the double-cone functional and its convergence to $2\sqrt{2}$ intact.

\subsection{Summary of affected published results}\label{subsec:affected}

Table~\ref{tab:corrections} collects the nineteen published or posted papers in our 2022--2026 trajectory whose violation claims or specific derivations require correction, alongside the targeted convention and coefficient repairs in \cite{ref26} and \cite{ref45} recorded above. What stands across the program is equally clear. The AQFT, modular-localization, and compact-test-function methods developed along the way remain sound, as do the pure quantum-mechanical benchmarks \cite{ref47}, the finite-dimensional sections of \cite{ref42,ref43}, the mode-space BRST squeezed-state construction \cite{ref17} (subject to spacetime-localization caveats), and the spin-$1/2$ dephasing channel \cite{ref45}. The constructive odd-field fermionic analyses \cite{ref18,ref19,ref20,ref23,ref24} and the core double-cone functional of \cite{ref26} stand when understood explicitly within the Klein-twisted dual algebra. Above all, our two strictly local free-field vacuum constructions approaching Tsirelson's bound—even Majorana bilinears \cite{ref27} and finite scalar Weyl polynomials \cite{ref39}—survive every test.

{\small
\setlength{\tabcolsep}{4pt}
\begin{longtable}{@{}>{\raggedright\arraybackslash}p{0.21\textwidth}>{\raggedright\arraybackslash}p{0.25\textwidth}>{\raggedright\arraybackslash}p{0.15\textwidth}>{\raggedright\arraybackslash}p{0.32\textwidth}@{}}
\caption{Published and posted results from 2022--2026 requiring correction, together with the verified disposition. Section numbers refer to the present paper. Two further papers with surviving core results (\cite{ref45}, delta-pulse factor of $2$; \cite{ref26}, extra $-i$ and $s \leftrightarrow s^\dagger$ convention swap) are noted in Section~\ref{subsec:other}.}
\label{tab:corrections}\\
\toprule
Paper & Construction / claim & Reported & Disposition \\
\midrule
\endfirsthead
\toprule
Paper & Construction / claim & Reported & Disposition \\
\midrule
\endhead
\midrule
\multicolumn{4}{r}{\footnotesize\itshape Continued on next page} \\
\endfoot
\bottomrule
\endlastfoot
PRD 106, 125020 \cite{ref15} & bilocal scalar cosines & $2.029$--$2.03$ & $[A,B]\neq 0$ across parties; bound $2$ at $[A,B]=0$ (\S\ref{subsec:other}) \\
PRD 107, 105001 \cite{ref16} & global squeezer; $\Delta_F(h,h)$ & $2\sqrt{2}$ (vac.) & global conjugation nonlocal; $\Delta_F$ fails off shell (\S\ref{subsec:other}) \\
PRD 107, 125013 \cite{ref42} & Sec.~5 Rindler mode sum & $\sum_i \operatorname{sech}$ & unnormalized sum can exceed one, yielding $S>2\sqrt{2}$; QM Secs.~2--3 stand (\S\ref{subsec:other}) \\
PLB 846, 138198 \cite{ref43} & Secs.~3--5 vacuum Mermin & $4$, $8\sqrt{2}$ & global dressing of product vacuum; QM Sec.~2 stands (\S\ref{subsec:other}) \\
PRD 108, 085026 \cite{ref30} & post-product $\cos(\phi_f+\phi_g)$ & Fig.~1 ($2.15$, $2.19$) & bilocal cosine; phase bound $2\sqrt{2}$ (\S\ref{subsec:unitary}) \\
PRD 109, 045020 \cite{ref44} & unitary Weyl CHSH / $M_3$ & Fig.~1 slice: $2.1239$ (recalc.) & unitary $M_3$ bound is $4$; Party~3 in Alice's wedge (\S\ref{subsec:unitary}) \\
NPB 1008, 116717 \cite{ref31} & unitary Weyl operators & $2.19$, $2.189$ & classical = quantum bound $2\sqrt{2}$ (\S\ref{subsec:unitary}) \\
Universe 10, 307 \cite{ref46} & spin-1 UDW dephasing & $2.59851$ (recalc.) & fixed settings: $1.78950$; optimized: $2.44138<S_{\rm opt}<2.55229$ (\S\ref{subsec:other}) \\
PRD 110, 065006 \cite{ref32} & unitary Weyl (wedges) & $2.00148$--$2.13046$ & classical = quantum bound $2\sqrt{2}$ (\S\ref{subsec:unitary}) \\
PRD 110, 085017 \cite{ref33} & Weyl + auxiliary Bell qubits & $2.14931$ & valid composite CHSH; does not certify field entanglement (\S\ref{subsec:other}) \\
Rev.\ Phys.\ 13, 100121 \cite{ref48} & 2025 review (bosonic secs.) & $2.149$, $2.034$--$2.045$, Fig.~1 & inherits \cite{ref30,ref31,ref33} and Sec.~5.5 filter bug; AQFT/SW review stands (\S\ref{subsec:singlefield}--\ref{subsec:other}) \\
EPJC 85, 334 \cite{ref34} & unitary Weyl (diamonds) & $2.067$--$2.103$ & classical = quantum bound $2\sqrt{2}$ (\S\ref{subsec:unitary}) \\
EPJC 86, 230 \cite{ref35} & Weyl-shifted signs & $2.02034$ & unattainable, sup~$2$; printed params give $S\simeq2$ at the quoted precision (\S\ref{subsec:singlefield}) \\
NPB 1017, 116942 \cite{ref36} & global vacuum reflections & $2.029$--$2.206$, $M_3 \le 3.56$ & $P_\Omega \notin \mathcal{A}(\mathcal{O})$, $[A_f,B_g]\neq 0$ (\S\ref{subsec:other}) \\
arXiv:2501.03960 \cite{ref49} & QM cat + joint projector & equal settings in Eq.~(18) & joint $P_0$, $z=z'=w=w'=1$; single-mode variant gives $2.74330$ (\S\ref{subsec:other}) \\
PRD 112, 085009 \cite{ref37} & $1/\cosh\phi$, $1/(1+\phi^2)$, $e^{-\phi^2}$ & $2.723$, $2.752$ & sup~$2$ in every state; modular $1.1987$, diamonds inconsistent (\S\ref{subsec:singlefield}) \\
PRD 113, 065008 \cite{ref38} & cat state + $\operatorname{sign}(\phi)$ & $2.012$ & $\mathcal{J}(\alpha)\equiv 0$, $E_{12}+E_{21}=0 \Rightarrow |S|\le 2$ in paper's basis (\S\ref{subsec:other}) \\
EPJC 86, 823 \cite{ref21} & scalar Weyl, $\Pi_{\hat f}$, $A_\epsilon$ & $2.295$, $2.3244$, $\approx 2\sqrt{2}$ & phase bound; nonlocal $\Pi_{\hat f}$; $\|A_\epsilon\|\to\infty$, norm.\ max $1.046$; modular/App.~C stand (\S\ref{subsec:singlefield}--\ref{subsec:unitary}) \\
PRD 114, L041702 \cite{ref22} & chiral vertex operators & $\to 2\sqrt{2}$ & $\langle W^2\rangle=-i$, charged CAR, missing cocycles (\S\ref{subsec:other}) \\
\end{longtable}
}

\section{Conclusions: the big lesson}\label{sec:conclusions}

Looking back over this sequence of papers, our approach to the Bell--CHSH inequality in relativistic quantum field theory has been explicitly constructive: the objective was to build local operators and evaluate their vacuum correlations directly. It has been a demanding journey, both in translating the structural theorems of Summers and Werner into explicit calculations and in uncovering the obstructions that invalidated many of our earlier scalar attempts. The organizing tools that survived every test are Tomita--Takesaki modular theory and modular localization, paired with observables matched to the algebra of each field: even Majorana bilinears \cite{ref27} in the fermionic case and finite Weyl polynomials approximating $\operatorname{sign}(\cos\phi)$ with mixed anticommuting local axes \cite{ref39} in the bosonic case.

A broader lesson is that boundedness and dichotomicity are never sufficient by themselves. Genuine operator commutativity across spacelike separation, strict control of the operator norm, real-valued local responses, and—for quasifree bosonic states—mixing noncommuting local quadratures inside an individual party's settings are all indispensable. Fine's joint-distribution criterion, made precise through the Hadamard covariance model of Section~\ref{subsec:singlefield} alongside the positive-contraction and phase-outcome bounds of Sections~\ref{subsec:singlefield}--\ref{subsec:unitary}, separates cleanly which published values in our program stand and which do not, as collected in Table~\ref{tab:corrections}. Placed together, both the mistakes and the constructions that overcame them form a coherent path from existence theorems to explicit vacuum witnesses.

Two major challenges lie ahead:
\begin{itemize}
\item Even Majorana bilinears provide a direct structural bridge to Majorana edge modes in Kitaev chains and superconducting nanowires \cite{ref28,ref29}. Designing a realistic simulation platform or experimental protocol for a Bell test based on these bilinears remains an open objective.
\item All of our explicit constructions so far apply to free quantum field theories. Extending them to interacting models is a much harder task: although the functional calculus $\operatorname{sign}(\cos\phi(h))$ remains dichotomic for any self-adjoint smeared field, an interacting field no longer obeys the c-number Weyl relations \eqref{eq:weylrel}. As a result, the axis operators no longer automatically anticommute, Bob's linear combinations are no longer guaranteed to remain contractions, and controlling the non-Gaussian correlations requires nonperturbative methods.
\end{itemize}

\section*{Acknowledgments}

The authors are deeply indebted to all the collaborators who joined them along this journey: D. O. R. Azevedo, J. C. A. Barata, J. G. A. Carib\'e, R. Corr\^ea da Silva, P. De Fabritiis, D. Dudal, R. Grossi, F. M. Guedes, T. Newton, G. Peruzzo, J. R. Apfata Quispe, and A. F. Vieira. The authors thank CNPq, CAPES, and FAPERJ for financial support. S. P. Sorella, I. Roditi, and M. S. Guimar\~aes are CNPq researchers under contracts 302991/2024-7, 319060/2025-0, and 309793/2023-8, respectively.

\section*{Use of AI}

Starting in 2026, we used ChatGPT and Claude to support the development and refinement of this work. We used ChatGPT (Astra) and Claude (Opus 5.5) extensively to edit the manuscript, reexamine our earlier results, and explore new lines of reasoning.

The review of our earlier work involved separate checks with ChatGPT and Claude. Comparing these two passes helped us identify and cross-check the errors and typographical mistakes documented in Table~\ref{tab:corrections}. We reviewed the resulting corrections and take responsibility for the analysis, conclusions, and final text of this article.

\end{document}